\UseRawInputEncoding
\documentclass[%
 aps,
 prd,
twocolumn,
superscriptaddress,
nofootinbib,
 amsmath,amssymb,
 aps,
]{revtex4-2}
\usepackage{natbib}
\usepackage{graphicx}
\usepackage{adjustbox}
\usepackage{dcolumn}
\usepackage{bm}
\usepackage[dvipsnames]{xcolor}
\usepackage{color, colortbl}
\usepackage{relsize}
\usepackage[mathlines]{lineno}
\usepackage{mathtools} 

\usepackage{stackengine}
\stackMath
\usepackage{xcolor}
\usepackage{dcolumn}
\usepackage{bm}
\usepackage{physics}
\usepackage{comment}
\usepackage{hyperref}
\usepackage{float}
\usepackage{soul}

\newcommand{\caseeqref}[2]{%
  \begingroup
  \edef\x{\endgroup
    \noexpand\def\csname caseeq@#2\endcsname{\theequation#1}}%
  \x
}

\begin{document}

\title{Disk formation and the lifetime of stars hosting small black holes}

\author{Nicolas Esser}
\email{nicolas.esser@yale.edu}
\affiliation{Service de Physique Th\'eorique, Universit\'e libre de Bruxelles, CP225 Boulevard du Triomphe, B-1050 Bruxelles, Belgium}
\affiliation{Department of Astronomy, Yale University, New Haven, CT 06511, USA}

\author{Peter Tinyakov}
\email{petr.tiniakov@ulb.be}
\affiliation{Service de Physique Th\'eorique, Universit\'e libre de Bruxelles, CP225 Boulevard du Triomphe, B-1050 Bruxelles, Belgium}

\date{\today}

\begin{abstract}

We study accretion onto small black holes inside main-sequence stars, focusing on the role of stellar rotation. We first consider a static black hole at the center of the star. If microscopic viscosity is the only mechanism for angular momentum transport in the stellar core, we find, in agreement with previous work, that an accretion disk forms once the black hole reaches a mass $m\gtrsim10^{22}\text{ g}$. The disk lowers the accretion rate below the Bondi rate, delaying stellar destruction by $\gtrsim10^7$ years. We then consider the effect of the black hole's motion within the star, as expected for a dynamically captured primordial black hole. In this case, the angular momentum of the accreted matter with respect to the black hole is reduced, pushing the onset of disk formation to significantly higher masses $m\gtrsim10^{26}\text{ g}$. At such masses, the disk no longer causes any significant delay. We conclude that stars capturing asteroid-mass primordial black holes are inevitably destroyed on a Bondi timescale.
\end{abstract}

\preprint{ULB-TH/26-26}
\maketitle

\section{Introduction}

In recent years, primordial black holes (PBHs) \cite{zeldovich,Hawking71} have been extensively studied as a promising dark matter (DM) candidate. 
However, a variety of observational probes have yielded no evidence for PBHs, tightly constraining their abundance and excluding them as the entirety of dark matter over most of the mass range \cite{Carr_2026}. Only the so-called ``asteroid-mass" window, between $\sim10^{17}$ and $\sim10^{23}$ g, remains partially unconstrained.

As a promising avenue for probing asteroid-mass PBHs, the interaction between such black holes and stellar objects of different kinds has attracted growing attention
(see e.g. \cite{Tinyakov2013NS,Tinyakov2013SF,Graham_2015,Fuller_2017}). In particular, their possible capture by main-sequence stars has been considered in several works \cite{Esser_2022,Oncins_2022,Caplan_2023,DeLorenci_2024,Baumgarte_2025,Baumgarte_2026}. Notably, it was shown that these PBHs should affect the stellar mass functions of some DM-rich ultra-faint dwarf galaxies by preferentially destroying their most massive stars \cite{Esser_2023}. The non-observation of this effect subsequently led to constraints on PBHs in part of the asteroid-mass range \cite{Esser_2025}. 

This result relies on captured PBHs being able to accrete their host stars from within, with an accretion timescale shorter than the star's current age. The key assumption was that the accretion proceeds at the Bondi rate \cite{Bondi,Shapiro_Teukolsky}, leading to the accretion time 
\begin{equation}
\tau_\text{Bondi}(m_0)=\frac{c_s^3}{4\pi G^2 \rho m_0}\simeq5\times 10^6\text{ yr}\left(\frac{10^{20}\text{ g}}{m_0}\right),
\label{eq:tau_acc_Bondi}
\end{equation}
where $c_s$ and $\rho$ are the sound speed and density in the stellar core, $m_0$ is the initial BH mass, and we have dropped an $\mathcal{O}(1)$ factor dependent on the matter equation of state. According to this estimate, PBHs with masses as low as $\sim 10^{17}\text{ g}$ 
could destroy their host stars within a short enough time.

Yet, the Bondi accretion rate used in 
Eq.~\eqref{eq:tau_acc_Bondi} is only valid if the accretion flow is 
steady, adiabatic, and spherically symmetric. In a star, radiative feedback from the infalling fluid and rotation of the stellar material may violate these assumptions. In particular, Refs.~\cite{Bellinger_2023,Caplan_2023,Santarelli_2024} argued that even mild radiative feedback can, under certain conditions, lead to long-lived ``Hawking stars" harboring PBHs, rather than their rapid destruction, thereby invalidating the constraints derived from ultra-faint dwarf galaxies.

However, these works themselves relied on ad hoc prescriptions for the radiative efficiency. The role of radiation was subsequently clarified in Ref.~\cite{Cantiello_2026}, where the full set of fluid equations governing accretion onto a black hole in a stellar core was solved with a self-consistent treatment of radiative feedback. It was found that radiation emitted in the vicinity of the black hole does not, in fact, suppress accretion and can even enhance it, so that the accretion remains Bondi-like even for BH masses close to the lower end of the asteroid-mass window.

With the radiative feedback issue now addressed, the main remaining concern regarding the validity of Bondi accretion is stellar rotation and, consequently, the rotation of the fluid falling onto the black hole. This subject was already considered some 30 years ago \cite{Markovic_rotation} and revisited more recently \cite{Gottlieb_2026}, albeit with different conclusions. In this work, we aim to clarify the situation. 

In particular, we show that, for a static black hole in the core of a rotating Sun-like star, microscopic viscosity arising from Coulomb collisions between charged particles is insufficient to dissipate angular momentum efficiently. In the absence of other dissipation mechanisms, the Bondi-like flow consequently gets stalled at the last stable orbit because of an excess of angular momentum of the stellar material. This results in the formation of a disk around the BH once it reaches a mass $\gtrsim 10^{22}\text{ g}$, in agreement with Ref.~\cite{Markovic_rotation}. We find that the early formation of such a disk would slow down accretion and extend the time until the star's final destruction by up to $\sim10^7$ years.

While magnetic fields or strong turbulent viscosity could still prevent disk formation, their presence and effects deep within stellar cores remain poorly understood, preventing us from reliably accounting for them as angular momentum sinks. Our main observation, however, is that a PBH captured by a star oscillates inside it, rather than sitting at rest exactly at its center. In this case, the angular momentum accreted with the matter flow is deposited primarily into the BH's orbital angular momentum rather than its spin. Correspondingly, the condition that the Bondi-like flow gets stalled at the last stable orbit is more difficult to satisfy, and the (quasi-)Bondi regime is maintained longer and over a wider range of parameters, with an accretion disk forming only at BH masses $\gtrsim10^{26}\text{ g}$ (assuming an initial BH mass of $\sim10^{17}\text{ g}$ and solar parameters). By this stage, disk formation occurs too late to significantly delay the star's eventual destruction. We therefore conclude that Eq.~\eqref{eq:tau_acc_Bondi} remains a valid description of the lifetime of stars that have captured asteroid-mass BHs, supporting the PBH constraints derived in Ref.~\cite{Esser_2025}.

The paper is organized as follows. In Sec.~\ref{sec:generalities}, we discuss general considerations regarding angular momentum limits for a black hole inside a star. In Sec.~\ref{sec:static}, we consider a static black hole, study the different regimes of angular momentum accretion in the presence of microscopic viscous dissipation, and identify the mass range in which disk formation is expected. In Sec.~\ref{sec:moving}, we account for the oscillatory motion of the black hole inside the star and determine the higher mass threshold for disk formation in this case. In Sec.~\ref{sec:disk_slowdown}, we estimate the slowdown of accretion due to the disk. Finally, we present our conclusions in Sec.~\ref{sec:conclusion}.

\section{Generalities}
\label{sec:generalities}

Throughout this paper, we consider black holes with masses $m\ll M_\odot$.
Given their extremely small size, we assume that both the BH and the region from which it accretes are negligibly small compared to the size of the star. We thus use the core parameters of the star throughout the rest of this work. For concreteness, all numerical estimates below are presented for a Sun-like star, with core density $\rho=150\text{ g}/\text{cm}^3$, sound speed $c_s=500\text{ km}/\text{s}$, and angular velocity $\Omega_\ast=3\times10^{-6}\text{ s}^{-1}$ \cite{Christensen_Dalsgaard_2021}. 

As the key parameter of our analysis, the stellar angular velocity requires additional comments. The value cited above is the solar surface rotation velocity. In the absence of a better-constrained value, we use it as a proxy for the core rotation rate. The latter may in fact range from one to a few times the surface value, although it remains poorly constrained \cite{Garcia_2007,Fuller_2019}. 
More generally, stellar rotation rates vary significantly from star to star, with many solar-mass stars rotating up to $\sim10$ times faster than the Sun, and some extreme cases reaching $\sim100$ times the solar rotation rate \cite{McQuillan_2014}. Most of the results presented below are straightforward to rescale to different values of $\Omega_\ast$. 

A black hole of mass $m$ cannot carry angular momentum exceeding
\begin{equation}
J_\text{max} = Gm^2/c.
\label{eq:Jmax}
\end{equation}
Stars whose total angular momentum exceeds this critical value cannot be completely accreted onto a BH without ejecting a large fraction of their matter, along with the excess angular momentum. Such a situation is not unrealistic, as even for the Sun, its angular momentum is estimated to be $\sim 0.25$ of the critical value \cite{Iorio_2012}. 

In addition, at every stage of accretion, two more conditions have to be satisfied for the Bondi-like regime to be (approximately) valid: (i) the already accreted angular momentum should not exceed the critical value corresponding to the current BH mass, and (ii) all matter reaching the BH should carry less specific angular momentum than it would have on the innermost stable circular orbit (ISCO). Explicitly, the latter condition reads 
\cite{MTW}
\begin{equation}
    l \leq l_\text{max}=2\sqrt{3}\psi Gm/c
    \label{eq:L_max}
\end{equation}
with $\psi=1$ $(1/3)$ for a Schwarzschild (Kerr) black hole. If either of these conditions is violated, quasi-spherical accretion cannot continue, and a disk must form. In practice, these two conditions turn out to be parametrically the same, so we will only verify the second one, Eq.~(\ref{eq:L_max}). 

In the next two sections, we examine the validity of this condition in cases of accretion onto a static and a moving BH. We assume spherically symmetric Bondi accretion as a crude approximation and check whether this condition holds, taking into account possible angular momentum transfer due to microscopic (also sometimes called `molecular') viscosity arising from Coulomb collisions in the stellar core. In view of the inherent uncertainties, we will ignore factors of order one.

\section{Static black hole}
\label{sec:static}

While our main interest lies in the case of moving BHs, we start by considering accretion onto a static BH located at the center of a star. This will allow us to introduce our notation as well as clarify some of the controversies in the literature.

\subsection{Effect of microscopic viscosity}
\label{sec:accretion_radius}

Assuming spherically symmetric Bondi accretion, one may define the Bondi radius
\begin{equation}
    r_b=Gm/c_s^2\simeq4\times10^{-14}R_\odot\left(\frac{m}{10^{20}\text{ g}}\right),
    \label{eq:Bondi_radius}
\end{equation}
which defines the sphere around the black hole inside which the incoming flow becomes supersonic\footnote{In the Bondi solution, the exact value of the transonic radius is $r_t=(5-3\Gamma)/4 \times r_b$, where $\Gamma$ is the polytropic exponent of the fluid \cite{Shapiro_Teukolsky}.}, so that no mechanical perturbations can propagate outward. To be conservative, let us consider a fluid element located in the equatorial plane of the star, where its specific angular momentum is maximal. We further assume that below $r_b$, angular momentum cannot be dissipated, since, as noted above, no perturbation can travel back out from this region. In this case, the specific angular momentum of fluid elements falling onto the BH from the Bondi radius is 
\begin{equation}
    l_b = r_b^2\Omega(r_b),
    \label{eq:AM_bondi}
\end{equation} 
with $\Omega(r)$ the angular velocity of the gas at radius $r$.

Making use of the Bondi solution, one may write the fluid radial velocity outside the Bondi radius as \cite{Shapiro_Teukolsky}
\begin{equation}
    v_b(r)= c_s\left(\frac{r_b}{r}\right)^{2}\text{ for }r>r_b,
    \label{eq:v_bondi_out}
\end{equation}
where we again ignored an $\mathcal{O}(1)$ factor depending on the polytropic exponent of the fluid. Since this velocity decreases rapidly with increasing $r$, one may think that viscosity has sufficient time to evacuate (transfer outwards) angular momentum of the infalling matter, and one may set $\Omega(r) = \Omega_\ast = \text{const.}$ outside of the Bondi radius $r>r_b$. In this case, all the matter would reach the BH with specific angular momentum $l_b$  \cite{Cantiello_2026,Gottlieb_2026}. 

However, there is an additional length scale where the inward angular momentum flow transported by accreted matter becomes comparable to the outward flow due to microscopic viscosity. The existence of this scale may be understood on dimensional grounds. It is clear that the angular velocity $\Omega_\ast$ cancels out as both momenta are proportional to it. The remaining parameters $v_b(r)$, $r$ and $\nu$, where $\nu\simeq4\text{ cm}^2/\text{s}$ is the kinematic viscosity in the stellar core \cite{Caleo_2016,Spitzer_1963}, should combine into a dimensionless quantity of order 1. 
This defines the corresponding radius 
\cite{Kouvaris_2014}
\begin{equation}
r_\nu=
c_s r_b^2/\nu = {G^2 m^2 \over \nu c_s^3}\simeq10^{-9}R_\odot\left(\frac{m}{10^{20}\text{ g}}\right)^2.
\label{eq:viscous_radius}
\end{equation}
For $r>r_\nu$, viscous dissipation is sufficiently rapid to remove excess angular momentum as the fluid falls inward, 
so that all parts of the flow rotate with the same angular velocity $\Omega(r) = \Omega_\ast$. However, for $r<r_\nu$, the radial velocity of the flow becomes too high for viscosity to dissipate angular momentum efficiently.

In fact, the radius $r_\nu$ is larger than the Bondi radius $r_b$ so long as
\begin{equation}
    m>\frac{c_s\nu}{ G}\simeq3\times10^{15}\text{ g}.
\end{equation}
Therefore, for black hole masses above this value, microscopic viscosity will not be able to dissipate the angular momentum of infalling fluid all the way down to the Bondi radius, so that the BH will accrete fluid elements that possess a specific angular momentum 
\begin{equation}
    l_\nu=r_\nu^2\Omega_\ast>l_b
    \label{eq:AM_viscous}
\end{equation}
which they had at $r=r_\nu$. Note that in view of Eq.~(\ref{eq:viscous_radius}) the radius $r_\nu$ increases as the BH mass grows.

\subsection{Angular momentum accretion onto a static BH}
\label{subsec:AM_accretion}

In a quasi-spherical picture, the BH accretes matter in sequential shells, hereafter assumed spherical for simplicity. Consider the moment when the BH has a mass $m>m_0$, with $m_0$ being its initial mass, and focus on the shell that is being accreted at this moment. We want to calculate the specific angular momentum of matter in this shell. 

This shell initially had a radius
\begin{align}
\begin{split}
\left[ {3(m-m_0) \over 4\pi\rho }\right]^{1/3} \simeq 
\left[ {3m \over 4\pi\rho }\right]^{1/3} \equiv r_i\\[5pt]
\simeq8\times10^{-6}R_\odot\left(\frac{m}{10^{20}\text{ g}}\right)^{1/3},
\label{eq:shell_radius}
\end{split}
\end{align}
where we have assumed $m_0\ll m$. As the BH mass grows from $\mu=m_0$ to $\mu=m$, the size 
of this shell decreases accordingly,
\begin{equation}
r(\mu) = r_i (1-\mu/m)^{1/3}.     
\end{equation}
In parallel, the radius below which the viscosity is inefficient grows from the value corresponding to $\mu=m_0$ to the value at $\mu=m$ according to 
\begin{equation}
r_\nu (\mu) = \left( {\mu\over m}\right)^2 r_\nu.
\end{equation}
Hereafter, with no argument specified, $r_\nu(\mu)$ is understood to be evaluated at $m$, i.e. $r_\nu\equiv r_\nu(m)$ as given by Eq.~(\ref{eq:viscous_radius}).

As long as the contracting shell is larger than the viscosity radius $r_\nu(\mu)$, the matter in the shell preserves its angular velocity so that its specific angular momentum decreases. When the size of the shell drops below $r_\nu(\mu)$, the angular momentum becomes conserved. Therefore, the specific angular momentum of the shell as it enters the BH is $l=r_c^2\Omega_\ast$, where $r_c$ is the shell radius at the crossing of 
$r_\nu(\mu)$, i.e. as determined by the equation $ r(\mu) =  r_\nu (\mu) \equiv r_c$. This gives the following equation for the BH mass $\mu$ that determines $r_c$: 
\begin{equation}
r_i \left(1-{\mu\over m}\right)^{1/3} = \left( {\mu\over m}\right)^2 r_\nu.
\label{eq:critical_mass}
\end{equation}
This equation has to be solved for $\mu$ at fixed $m_0$ and $m$. The solutions behave differently depending on the relative values of $r_i$ and $r_\nu$. If $r_i \ll r_\nu$, in order to satisfy Eq.~(\ref{eq:critical_mass}) one must have $\mu/m\ll 1$, which implies $r_c\simeq r_i$. In the opposite case  $r_i \gg r_\nu$, one has $1-\mu/m\ll 1$ and therefore $r_c \simeq r_\nu$. The value of $m$ determines which of the two possibilities is realized: at low masses $r_i$ is larger than $r_\nu$ (note that it contains a lower power of $m$), while at high masses the situation is the opposite. The transition between the two regimes happens at the mass $m_t$ satisfying $r_i = r_\nu$, which gives 
\begin{equation}
    m_t = \left(\frac{3}{4\pi\rho}\right)^{1/5} \left(\frac{\nu c_s^3}{ G^2}\right)^{3/5}\simeq2\times10^{22}\text{ g} .
\end{equation}

\begin{figure}[h!]
	\includegraphics[width=\linewidth]{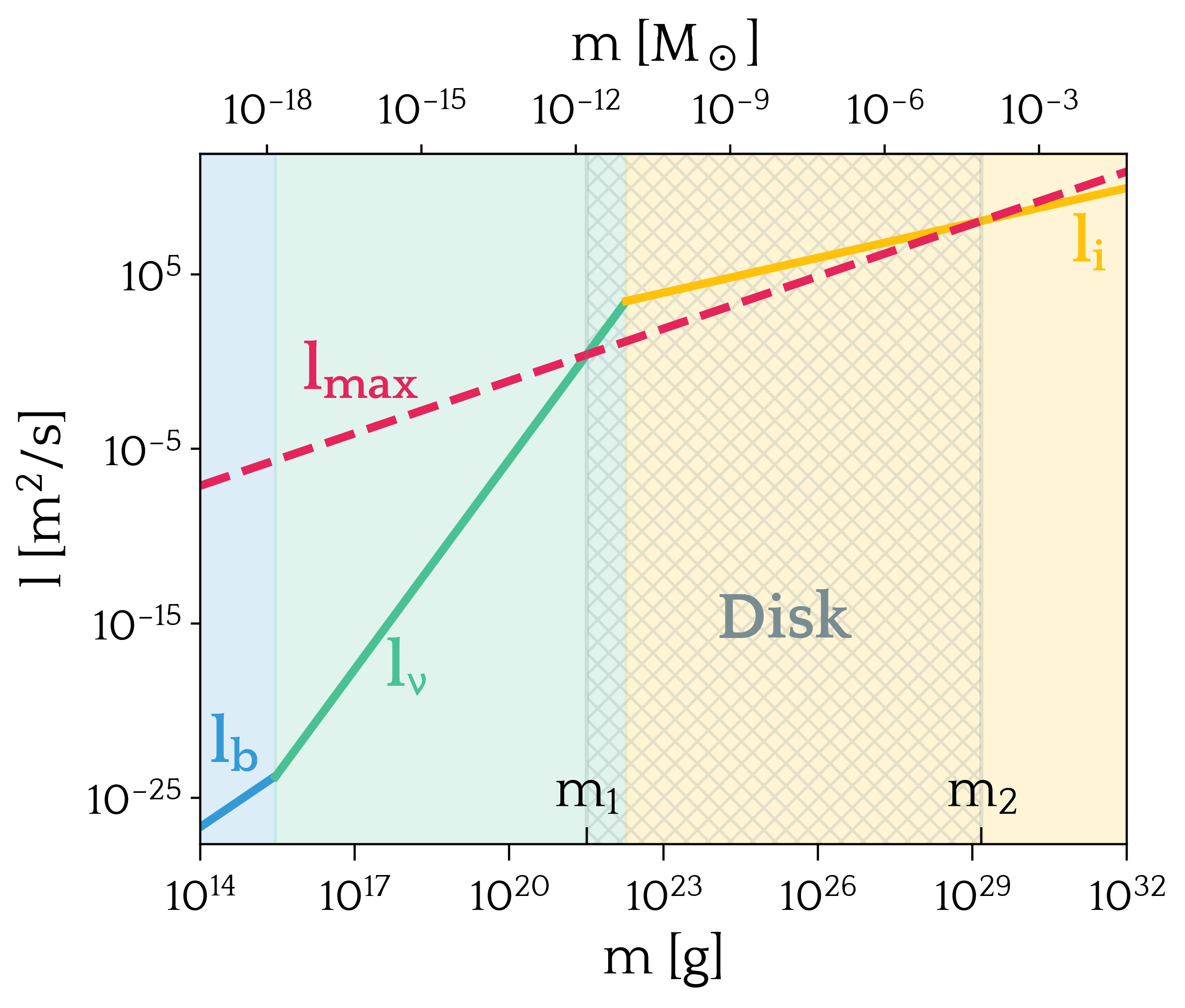}
	\caption{Specific angular momentum of the fluid elements accreted by a static BH as a function of its mass. The growth proceeds through a Bondi-radius-limited phase ($l_b$), a viscosity-limited phase ($l_\nu$) and an initial-distance-limited phase ($l_i$). Once the angular momentum exceeds the maximum allowed value $l_\text{max}$, an accretion disk forms to shed the excess. We use the standard parameter values described in the main text.}
	\label{fig:AM_growth}
\end{figure}

In summary, as the BH accretes the star, its angular momentum growth proceeds through three stages. At (very) low BH masses, it accretes the angular momentum from the Bondi radius, Eq.~(\ref{eq:AM_bondi}). At intermediate masses, the accreted angular momentum is limited by viscous dissipation and is given by $l_\nu$, Eq.~(\ref{eq:AM_viscous}). Finally, at high BH masses, the specific angular momentum of the accreted shells is the same as they initially had, $l_i = r_i^2\Omega_\ast$, with $r_i$ defined in Eq.~\eqref{eq:shell_radius}. 
The situation is depicted in Fig.~\ref{fig:AM_growth} by the solid curve. The three different regimes are marked by different colors. 

\begin{figure}[h!]
	\includegraphics[width=\linewidth]{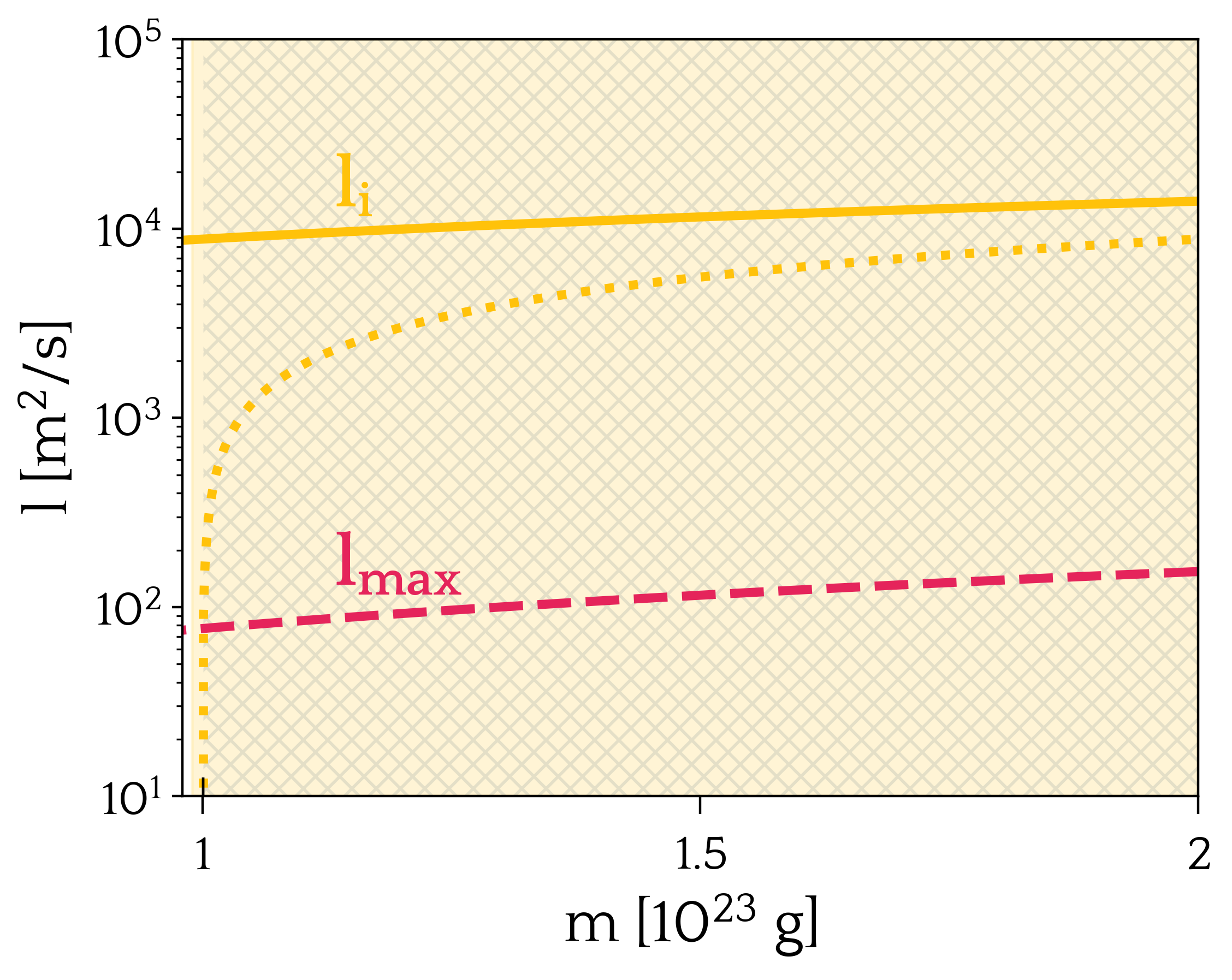}
	\caption{Specific angular momentum of the fluid elements accreted by a static BH of initial mass $m_0=10^{23}\,\mathrm{g}$, as a function of its mass. The exact value (dotted line), calculated without neglecting $m_0$ in Eq.~\eqref{eq:shell_radius}, quickly converges to the approximation that neglects $m_0$ (solid yellow line).}
	\label{fig:AM_growth_inimass}
\end{figure}

A comment is in order at this point. We have derived this picture assuming $m_0\ll m$. One may check, however, that brief initial moments of $m\sim m_0$ do not change it: the angular momentum of the accreted matter converges to that given by Fig.~\ref{fig:AM_growth} after the BH has accreted a few times its initial mass. This is illustrated in Fig.~\ref{fig:AM_growth_inimass}, where the dotted line shows the specific angular momentum $l_i$ computed from Eq.~\eqref{eq:shell_radius} without neglecting $m_0$, for a BH of initial mass $m_0=10^{23}\,\mathrm{g}$. The solid yellow and dashed red lines are the same as in Fig.~\ref{fig:AM_growth}, but the x-axis covers a much narrower range.

\subsection{Maximum angular momentum and disk formation}

Now that we have calculated how much angular momentum the accreted matter carries at different stages of accretion, we must check whether the condition (\ref{eq:L_max}) is satisfied. Using Eq.~\eqref{eq:Bondi_radius}, we find that this limit is never reached during the Bondi radius-limited angular momentum accretion phase. However, once angular momentum starts being transferred from a larger, viscosity-limited radius \eqref{eq:viscous_radius}, the limit is reached for masses
\begin{align}
\begin{split}
    m>m_1=\frac{c_s^2}{G}\left(\frac{2\sqrt{3}\nu^2}{c\Omega_\ast}\right)^{1/3}\simeq3\times10^{21}\text{ g}.
\end{split}
\label{eq:mcrit_AM_low}
\end{align}
Therefore, $m_1$ is the minimum mass for disk formation; above this mass, individual shells come in with too much angular momentum and must get rid of it before entering the black hole. A Bondi-like accretion becomes inconsistent, and a disk must form, slowing down the accretion. 

Similarly, in the limit where the incoming angular momentum is determined by the initial radius of the shells, one finds from Eqs.~\eqref{eq:L_max} and \eqref{eq:shell_radius} that a disk must be present when
\begin{align}
\begin{split}
    m<m_2=&\left(\frac{3}{4\pi\rho}\right)^2\left(\frac{\Omega_\ast c}{2\sqrt{3} G}\right)^3\simeq1.5\times10^{29}\text{ g}.
    \label{eq:mass_crit_shell}
\end{split}
\end{align}
We conclude that, in a Sun-like star, the accretion disk formed at $m_1$ must be sustained until the black hole grows to $m_2\sim10^{29}\text{ g}$, at which point Bondi-like accretion may resume, in broad agreement with Ref.~\cite{Markovic_rotation}\footnote{Note that Ref.~\cite{Markovic_rotation} used $\nu=20\text{ cm}^2/\text{s}$ in their calculations.}. The mass range where disk formation is expected is shown as the hatched region in Fig.~\ref{fig:AM_growth}.

As we will show in Sec.~\ref{sec:disk_slowdown}, the presence of a disk throughout most of the mass-growth range drastically slows accretion below the Bondi rate. At the mass given by Eq.~\eqref{eq:mcrit_AM_low}, the remaining Bondi accretion time is $\sim10^5\text{ yr}$. However, disk formation instead increases the remaining stellar lifetime to $\sim10^{7}\text{ yr}$.

To conclude this section, it is worth noting that mechanisms other than microscopic viscosity have been proposed in previous works for transporting angular momentum. In particular, in the specific case of stellar material accreted by a central BH, magnetic fields have been suggested as a way to extract angular momentum from infalling shells. Their role is still debated: while Ref.~\cite{Markovic_rotation} found that magnetic torques could increase the critical mass for disk formation, Ref.~\cite{Cantiello_2026} concluded that they should have no dynamical effect on the flow, and therefore no effect on the accretion process.

More generally, magnetic fields, macroscopic turbulent motions and gravity waves have all been considered as possible angular momentum transport mechanisms in stellar interiors \cite{Aerts_2019}, and their effect is sometimes parametrized as a single additional viscosity that can exceed the microscopic kinematic viscosity $\nu$ by several orders of magnitude \cite{Dumont_2021}. Such efficient transport is needed to account for the solar rotation profile inferred from helioseismology, in which the radiative zone spins almost uniformly, at nearly the same rate as the convective envelope \cite{Howe_2009}. These processes nonetheless remain only partially understood, and their efficiency deep in the core, where helioseismic constraints are weak, is still unclear~\cite{Eggenberger_2019}. 

Yet the deep core is precisely where accretion onto the BH takes place, as indicated by the characteristic radii in Eqs.~\eqref{eq:Bondi_radius}, \eqref{eq:viscous_radius} and \eqref{eq:shell_radius}. If these additional transport mechanisms were efficient deep in the stellar core, they would keep the gas corotating with the star down to the Bondi radius, so that the angular momentum accreted by the BH would always be set there (i.e. to $l_b$; see Eq.~\eqref{eq:AM_bondi}), as assumed in Ref.~\cite{Gottlieb_2026}. As this is not guaranteed, we have adopted a conservative approach and restricted ourselves to angular momentum transport by microscopic viscosity, which originates from well-understood Coulomb collisions in the plasma.

\section{Moving black hole}
\label{sec:moving}

While we have found in the previous section that a disk must form around the black hole, preventing Bondi accretion, this conclusion holds only for a static BH, for which the entirety of the accreted angular momentum is transferred to its spin. However, if the black hole is moving within the star -- as expected for a primordial black hole captured dynamically \cite{Esser_2022,DeLorenci_2024} -- the rotation of the stellar matter will instead drive the BH into orbital corotation with the surrounding stellar medium. We will now show that most of the angular momentum of accreted matter will be transferred to the BH orbital momentum,  with only a subdominant fraction contributing to its spin, thus eliminating the conditions for disk formation in a large part of the parameter space.

\subsection{Equation of motion}

A freshly captured black hole moves inside the star with an amplitude initially comparable to the size of the star and a velocity marginally exceeding the speed of sound. In this regime, the BH loses energy mostly to dynamical friction \cite{Esser_2022}. As both the amplitude of the oscillations and the velocity decrease, the BH motion becomes subsonic and confined to the core. Dynamical friction becomes inefficient \cite{Ostriker:1998fa}, and the accretion of matter, together with gravity, starts to determine the BH dynamics. For simplicity, we will ignore the initial stages and consider the BH motion in the stellar core, which we will model as a sphere of uniform density. 
We will explain in Sec.~\ref{sec:sinking} why these approximations, although seemingly crude at first, do not significantly affect our results.

In the above approximations, the equation of motion of the black hole inside the star is written as
\begin{equation}
    \ddot{\boldsymbol{r}}=-\frac{4\pi G\rho}{3}\boldsymbol{r}-\frac{\dot{m}}{m}\left(\dot{\boldsymbol{r}}-\boldsymbol{\Omega_\ast}\times\boldsymbol{r}\right),
    \label{eq:EoM}
\end{equation} 
with $\bm{r}$ and $m$ being the BH position vector and mass.
The first term describes the gravitational pull of the enclosed stellar mass, the second accounts for momentum conservation as the BH mass increases, while the third represents momentum transfer from the accreted matter.

If accretion is neglected, $\dot m/m=0$, Eq.~(\ref{eq:EoM}) describes three decoupled harmonic oscillators of the same frequency 
\begin{equation}
    \omega=\sqrt{4\pi G\rho/3}\simeq6\times 10^{-3}\text{ s}^{-1}\left(\frac{\rho}{150\text{ g}/\text{cm}^3}\right)^{1/2}.
    \label{eq:omega_dyn}
\end{equation}
The motion of the BH is then a combination of three independent oscillations, which can alternatively be viewed as a superposition of an oscillation along the $z$-axis and two opposite rotations in the $xy$-plane, all with the same frequency $\omega$, but with independent amplitudes and phases. We will assume in what follows that the $z$-axis is chosen along the direction of $\boldsymbol{\Omega_*}$. 

Accounting for non-zero and time-varying $\dot m/m$ generally makes Eq.~\eqref{eq:EoM} analytically unsolvable. However, further approximations allow one to simplify the problem. First, we note that the motion along the $z$-axis decouples and, moreover, is independent of the stellar rotation. The corresponding equation reads 
\begin{equation}
    \ddot z + \omega^2 z + {\dot m \over m} \dot z = 0. 
\end{equation}
In the approximation of a slowly varying BH mass, $\dot m/m \ll \omega$, the general solution is 
\begin{equation}
    z(t)  = \text{Re} \left[ z_0\left( {m_0\over m} \right)^{1/2} \text{e}^{ i \omega t} \right] 
    \label{eq:z(t)}
\end{equation}
with $z_0$ being a complex constant. It describes oscillations with an amplitude decreasing as $ 1/\sqrt{m}$. 

The motion in the $xy$-plane is conveniently described in terms of the complex variable $\xi = x+i y$, for which Eq.~\eqref{eq:EoM} gives 
\begin{equation}
    \ddot \xi + \omega^2 \xi + {\dot m \over m} \dot \xi  - 
    i {\dot m \over m} \Omega_* \xi = 0. 
\end{equation}
In the same approximation as before, the two independent solutions to this equation are
\begin{equation}
    \xi(t) = D_\pm \left( {m_0\over m} \right)^{1/2\,\mp\, \Omega_*/2\omega} 
    \text{e}^{\pm i \omega t}
    \label{eq:xi(t)}
\end{equation}
where $D_\pm$ are two arbitrary complex constants. 
The solution with the upper/lower signs describes a co-/counter-rotation of the BH and the star. In both cases, the size of the orbit decreases with the accumulation of the BH mass: since $\Omega_*/\omega \ll 1$, the first term in the exponent dominates. As expected, the size of the corotating orbit decreases slightly more slowly than that of the counter-rotating one. 

We note at this point, for later comparison, that the evolution of the orbital angular momentum of the black hole may be computed directly from the equation of motion \eqref{eq:EoM} as
\begin{equation}
	\dot{\bm{L}}=\dot m\bm{r}\times(\bm{\Omega_\ast}\times\bm{r})=\dot m\Omega_\ast(-xz,-yz,x^2+y^2).
    \label{eq:orbital_momentum_growth}
\end{equation}
We will see below that most of the angular momentum accreted by a moving BH contributes to its orbital momentum, rather than to its spin.

The validity of the approximations used to obtain the solutions (\ref{eq:z(t)}) and (\ref{eq:xi(t)}) relies on both $\dot m /m$ and $\ddot m/m$ being small. Unlike in the static case, accretion onto a moving BH is not yet quantitatively understood. While the process is certainly environment-dependent, simulations have shown that Bondi accretion can often be reasonably extended to the moving case, provided the BH motion is subsonic.
In this case, replacing $c_s \rightarrow (c_s^2 + v^2)^{1/2}$ in the accretion rate, where $v$ is the relative velocity between the BH and the surrounding medium, often provides a good description (see e.g. \cite{Edgar_2004} and references therein). For a subsonic BH, $v \lesssim c_s$, we then expect at most $O(1)$ deviations from the standard Bondi accretion rate and will adopt the latter, in the absence of a more accurate analytical treatment. We then have
\begin{equation}
    {\dot m\over m} =\frac{4\pi G^2\rho m}{c_s^3} 
    \simeq 7\times 10^{-15} \text{ s}^{-1} \left({m\over 10^{20}\text{g}}\right),
    \label{eq:dot_m/m}
\end{equation}
in agreement with Eq.~\eqref{eq:tau_acc_Bondi}. We find, therefore, $\dot m /m \ll \omega$ for all BH masses relevant to us.
Note that Eq.~\eqref{eq:dot_m/m} also implies
$d(\dot m /m)/dt \sim \ddot m /m \sim (\dot m /m)^2 \ll \omega^2$, as is required for the solutions (\ref{eq:z(t)}) and (\ref{eq:xi(t)}) to be a good approximation.

\subsection{Angular momentum accretion and disk formation}
\label{sec:AM_acc_and_disk_moving_case}

When the black hole is moving, the accretion by sequential shells of matter concentric with the star is no longer an adequate picture. For shells that have an infall velocity much larger than the speed of the BH -- i.e., the ones close to the BH -- it is still approximately valid. However, for remote shells that are much slower than the BH, such a picture is completely irrelevant: the parts that are in front of the BH will arrive at it much faster, while those behind will never catch up. Clearly, there exists a characteristic distance $r_m$ from the BH at which one regime changes to the other. This distance is parametrically given by the radius at which the velocity of the (unperturbed) Bondi flow, as given by Eq.~\eqref{eq:v_bondi_out}, is comparable to that of the moving BH.  This yields
\begin{equation}
r_m=\sqrt{\frac{c_s}{v}}\,r_b,
\label{eq:r_acc}
\end{equation}
where $v$ is the BH velocity relative to the stellar material. 
Since the BH motion is subsonic, one has $r_m > r_b$. So, the moving BH sweeps through the star, accreting matter within the distance $\sim r_m$ from its trajectory rather than from shells concentric with the star. One may also check that for BHs in the asteroid-mass range and above, one has $r_m\ll r_\nu$, so in the moving BH case the viscosity effects can be neglected. 

In order to estimate the angular momentum of matter at the moment it is accreted onto the BH, we will assume that all the matter contained within the collection radius $r_m$ from the BH at a given moment of time will eventually be accreted. By definition of $r_m$, this will happen on a timescale which is just enough for a BH to move along its trajectory by one collection radius -- sufficiently slowly to be roughly treated as static, but sufficiently fast to avoid accreting shells beyond $r_m$. With respect to the BH, the matter within $r_m$ has at most the specific angular momentum of order 
\begin{equation}
    l_m \sim r_m^2\Omega_*. 
    \label{eq:l=r2_Omega}
\end{equation}
This angular momentum will be preserved until the matter reaches the BH. 

The velocity 
$v= \left| \dot{\bm{r}} - \bm{\Omega_\ast} \times \bm{r} \right|$ of the BH relative to the stellar material can be determined from the solutions \eqref{eq:z(t)} and \eqref{eq:xi(t)}. Since numerically $\Omega_*/\omega \sim 5\times 10^{-4}\ll 1$, we may neglect the effect 
of stellar rotation on the estimate of $v$. To order of magnitude, we then have 
\begin{equation}
    v \sim \left( {m_0\over m }\right)^{1/2} \omega D    
\end{equation}
with $D=\sqrt{|D_-|^2+|D_+|^2 + |z_0|^2}$ being the initial amplitude of the BH motion inside the star. Neglecting, as mentioned above, the initial stages when the BH is not yet completely inside the stellar core, we use the value $D\simeq 0.15 R_\odot$ as an estimate. 

As the BH mass grows, the accretion flow speeds up. At the same time, the BH velocity (as well as the amplitude of its oscillations in the star) decreases. Both factors contribute to the increase of $r_m$. When it becomes comparable to the amplitude of the BH oscillations, the ``sweeping" regime stops, and the accretion gradually transitions to the static regime. Comparing Eqs.~\eqref{eq:xi(t)} and \eqref{eq:r_acc}, we find that this occurs once the BH mass exceeds $m_1$, where
\begin{align}
\begin{split}
    m_1=\left(\frac{m_0^3c_s^6D^6\omega^2}{G^4}\right)^{1/7}\simeq9\times10^{25}\text{ g}\left(\frac{m_0}{10^{17}\text{ g}}\right)^{3/7}.
    \label{eq:m_transi}
\end{split}
\end{align}
For black hole masses much larger than this value, the BH accretes by concentric shells as described in Sec.~\ref{sec:static}. 

\begin{figure}[h!]
\includegraphics[width=\linewidth]{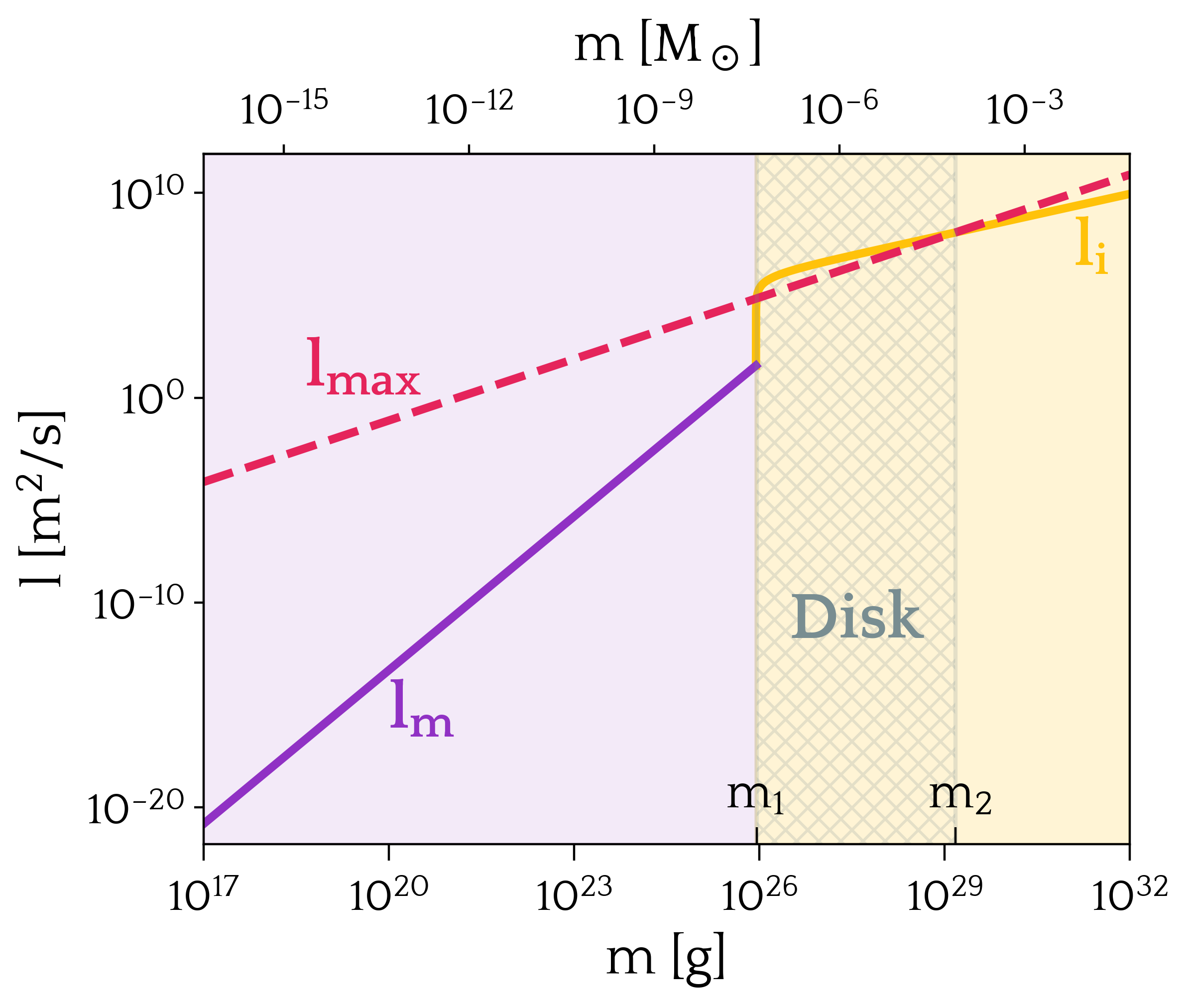}
	\caption{Specific angular momentum of the fluid elements accreted by a moving BH as a function of its mass. The growth proceeds through a velocity-limited phase ($l_m$) and an initial distance-limited phase ($l_i$). At the transition between these two phases, the angular momentum exceeds the maximum allowed value $l_\text{max}$, and an accretion disk forms to shed the excess. We use the standard parameter values described in the main text.}
	\label{fig:AM_growth_moving}
\end{figure}

The smaller collection radius at the ``sweeping" stage results in a smaller specific angular momentum of matter reaching the BH, compared to the static case. In fact, one can easily check that the limit of Eq.~\eqref{eq:L_max} is never reached in this regime. However, once the transition to the static case occurs, the specific angular momentum of accreted shells starts growing and quickly saturates the limit of Eq.~\eqref{eq:L_max}, leading to the formation of a disk. The resulting physical picture is illustrated in Fig.~\ref{fig:AM_growth_moving}. 

We thus find that a moving black hole can grow in a Bondi-like manner over several orders of magnitude before the disk is formed at the BH mass around $m_1\sim 10^{26}\text{ g}$, assuming a BH starting at the lower end of the asteroid-mass window. The disk then persists until the BH reaches a mass $m_2\sim10^{29}\text{ g}$ (see Eq.~\eqref{eq:mass_crit_shell}).

The mass window $m_1<m<m_2$ where the disk is present depends on the initial BH mass $m_0$ through $m_1$, and on the stellar rotation  $\Omega_*$  through $m_2$. Comparing Eqs.~\eqref{eq:mass_crit_shell} and \eqref{eq:m_transi}, we find that the window closes ($m_1\geq m_2$), so that no disk ever forms, for a BH with initial mass $m_0\gtrsim10^{24}\text{ g}$ in a star rotating like the Sun. The same happens for a seed as light as $10^{17}\text{ g}$ if the star rotates $\sim 10$ times slower than the Sun. Overall, and unsurprisingly, disks form and last longer for lighter BH seeds and faster-rotating stars. Importantly, however, $m_1$ does not depend on $\Omega_\ast$: faster rotation can extend the disk phase, but cannot make it start earlier. For seeds in the asteroid-mass range, we will show in Sec.~\ref{sec:disk_slowdown} that disks forming at $m_1\gtrsim10^{26}\text{ g}$ cannot slow down accretion enough to prevent the destruction of the star on a Bondi timescale.

Finally, note that multiplying Eq.~(\ref{eq:l=r2_Omega}) by $\dot m$ gives an estimate for the rate  of the BH spin change, 
\begin{equation}
\dot  S \sim \dot m\, r_m^2 \Omega_*.
    \nonumber
\end{equation}
This can be compared to the growth rate of  the orbital momentum, 
Eq.~(\ref{eq:orbital_momentum_growth}). We see that 
\begin{equation}
    \dot  S\ll \dot  L
\end{equation}
as long as $r_m$ is much smaller than the orbit size, i.e., throughout the whole sweeping stage.

\subsection{BH sinking to the core}
\label{sec:sinking}

The calculations of the previous section assume a constant matter density and a subsonic BH speed. These assumptions are approximately satisfied in the stellar core, namely, in the inner $\sim15\%$ of the stellar radius. Indeed, using a 1D solar model \cite{Siessmodel} and considering, for simplicity, a BH that follows a circular orbit within the star, we find that its motion is subsonic for $r \lesssim 0.15\,R_\odot$, such that dynamical friction can be neglected. Furthermore, in this region, the density varies only by a factor of $\sim 2.5$, between approximately $60$ and $150\,\mathrm{g\,cm^{-3}}$. 

However, following capture, the black hole initially oscillates with an amplitude comparable to the stellar radius, traversing regions whose density varies by several orders of magnitude, while its velocity remains supersonic over most of its trajectory. We therefore have to consider the effect of these initial stages separately. During this phase, the BH will accumulate some mass, and, in general, might form a disk even before reaching the core. We will see that both effects can be safely neglected. 

Let us first estimate how much the BH mass can change between capture and sinking into the core. Suppose, conservatively, that the black hole is captured on a roughly circular orbit of radius $\sim R_\odot$. Let us {\em not} take into account the effect of dynamical friction at this stage, so that all sinking is due to the BH mass change. This will maximize the latter. 
Neglecting the effect of stellar rotation on the BH motion (cf. Eq.~\eqref{eq:xi(t)}), the BH orbital angular momentum is conserved, so that $m_i r_i v_i = m_f r_f v_f$. At the stellar surface, the circular velocity is $v_i \simeq 435\,\mathrm{km\,s^{-1}}$, while at $0.15 R_\odot$ we find $v_f \simeq 490\,\mathrm{km\,s^{-1}}$ \cite{Siessmodel}. From angular momentum conservation, this implies $m_f \simeq 6\, m_i$, i.e. the BH grows at most by a factor of about 6 before reaching the inner core. When dynamical friction is taken into account, the BH angular momentum actually decreases, implying a shorter sinking time and a smaller $m_f$. We see that the initial stage of BH sinking, from capture until it becomes confined in the inner core, does not significantly change its mass. 

Now, given that the BH motion is supersonic before reaching $0.15R_\odot$, we expect the accretion radius \eqref{eq:r_acc} to be smaller than inside the core, leading to a smaller spin growth per unit accreted mass. 
The condition (\ref{eq:L_max}), therefore, cannot be violated at this stage. 

We conclude that PBHs reach the core -- where our assumptions of uniform density and subsonic velocities are valid -- rapidly and with only a small growth in both mass and spin. Accounting for the initial mass growth and motion at $r\gtrsim0.15R_\odot$ therefore cannot qualitatively alter the result in Eq.~\eqref{eq:m_transi}, because of its weak dependence on the initial BH mass.

\section{Accretion slowdown due to the disk}
\label{sec:disk_slowdown}

As we have seen in the previous sections, in most cases, a disk will form around the black hole within the star. It may drastically suppress accretion and delay the destruction of the host star. Here, we estimate the extent to which accretion is slowed down because of the disk.

So far, we have assumed that all captured fluid elements lie in the equatorial plane of the star, such that their specific angular momentum was always given by $l=r^2\Omega_\ast$, where $r$ represents the distance from the black hole at which the angular momentum was being accreted. The condition for avoiding disk formation was $l<l_\text{max}$, with the latter quantity defined in Eq.~\eqref{eq:L_max}.

In reality, however, some fluid elements that start at a distance $r$ from the black hole lie above or below it while having the same distance from the star's rotation axis as the black hole itself. Such elements have little to no angular momentum relative to the BH and can therefore be captured even after a disk has formed. Accretion is thus more realistically viewed as consisting of two components: a torus of fluid elements at large equatorial distances from the BH, whose large angular momentum relative to the BH can slow their accretion, and a funnel component formed by elements located above or below the BH, which have much lower angular momentum relative to the BH and can therefore fall directly inward without being limited by angular momentum.

Formally, the condition for capture becomes \cite{Kouvaris_2014}
\begin{equation}
l=r^2\Omega_\ast\sin^2\theta\leq l_\text{max},
\label{eq:cond_funnel_and_torus}
\end{equation}
where we have introduced an additional factor of $\sin^2\theta$, with $\theta$ denoting the polar angle in spherical coordinates centered on the BH, assuming that the star rotates about its $z$-axis. This condition fixes the maximum angle $\theta_c$ from which fluid elements can enter the black hole without needing to shed angular momentum.

We assume that only fluid elements satisfying Eq.~\eqref{eq:cond_funnel_and_torus} are accreted, each at the Bondi rate. The resulting accretion rate is thus the Bondi rate modulated by a damping factor $\eta$, given by the ratio of the area of the regions of the sphere of radius $r$ with $\theta<\theta_c$ (or $\theta>\pi-\theta_c$) to the total area of the sphere. One finds
\begin{equation}
    \eta=1-\cos\theta_c=1-\sqrt{1-l_\text{max}/l}.
\end{equation}
The accretion rate follows as $\dot m= \eta\,\dot m_\text{Bondi}$, with $\dot m_\text{Bondi}=(m^2/m_0)/\tau_\text{Bondi}$ \cite{Shapiro_Teukolsky} and $\tau_\text{Bondi}\equiv\tau_\text{Bondi}(m_0)$ defined in Eq.~\eqref{eq:tau_acc_Bondi}. Integrating this equation, one may find the mass growth $m(t)$ of the black hole, which depends on the radius from which angular momentum is accreted. 

When the latter radius is given by $r_\nu$ (static case) or $r_m$ (moving case), $l$ grows faster with $m$ than $l_\text{max}$. Consequently, as the mass increases, the funnel becomes thinner, and the torus thicker. One finds that the time taken to grow from the mass $m_1$ corresponding to disk formation to a mass $m\gg m_1$ is
\begin{align}
t\simeq\tau_\text{Bondi}(m_1)\times
\begin{dcases}
\left(m/m_1\right)^2 &\text{ when }r=r_\nu \\[5pt] 4\,(m/m_1)^{1/2} &\text{ when }r=r_m.
\label{eq:time_funnel_and_torus_mdmin}
\end{dcases}
\end{align}
Once angular momentum starts being accreted from the shells' initial radius $r_i$, $l$ increases more slowly with mass than $l_\text{max}$, causing the funnel to grow and the torus to become thinner as the BH mass increases, until the torus fully disappears at $m_2$ and Bondi accretion can resume. Growing from a mass $m\ll m_2$ up to $m_2$ in this regime takes a time
\begin{equation}
t\simeq\tau_\text{Bondi}(m)\times
\frac{3}{2}\left(m/m_2\right)^{-1/3}\text{ when }r=r_i
\label{eq:time_funnel_and_torus_mdmax}.
\end{equation}

For a Sun-like star and a static BH with initial mass $m_0<m_1$, a disk forms at $m_1\sim3\times10^{21}\text{ g}$, when the accreted angular momentum is set by the viscous radius $r_\nu$. Above the transition mass $m_t\sim2\times10^{22}\text{ g}$, it is limited by $r_i$ instead, and the disk persists until the BH reaches $m_2\sim1.5\times10^{29}\text{ g}$ (see Fig.~\ref{fig:AM_growth}). Adding the times given by the first line of Eq.~\eqref{eq:time_funnel_and_torus_mdmin} and by Eq.~\eqref{eq:time_funnel_and_torus_mdmax}, both evaluated at $m=m_t$, we find that the BH takes $\sim1.4\times10^7\text{ yr}$ to grow from $m_1$ to $m_2$, about $100\times$ longer than at the Bondi rate. Most of this time is spent around $m_t$, where the funnel is narrowest and accretion is suppressed by a factor of up to $\sim400$. Seeds with $m_0>m_1$ form a disk almost immediately (see Fig.~\ref{fig:AM_growth_inimass}) and skip part of this phase, so their delay is shorter ($\lesssim10^6\text{ yr}$ for $m_0=10^{23}\text{ g}$). For the lightest seeds, the initial Bondi phase lasts much longer than the disk phase, and the disk has little effect on the lifetime of the star. However, the disk becomes important for all asteroid-mass seeds with $m_0\gtrsim4\times10^{19}\text{ g}$, including those with $m_0>m_1$, for which the delay it causes exceeds the Bondi time of Eq.~\eqref{eq:tau_acc_Bondi}.

For a moving BH, the angular momentum accreted from $r_m$ stays below the ISCO value ($l_m<l_\text{max}$) for all relevant parameters, so a disk only forms once accretion reverts to the static regime, where the accreted angular momentum is limited by $r_i$. For a seed of $m_0=10^{17}\text{ g}$, the disk forms at $m_1\sim9\times10^{25}\text{ g}$ and disappears at $m_2\sim1.5\times10^{29}\text{ g}$ (see Fig.~\ref{fig:AM_growth_moving}). From Eq.~\eqref{eq:time_funnel_and_torus_mdmax} with $m=m_1$, the remaining accretion time is then $\sim90\text{ yr}$. This is longer than the $\sim5\text{ yr}$ predicted by Bondi accretion over the same mass range, but negligible compared with the initial Bondi phase of $\sim5\times10^9\text{ yr}$. Heavier seeds have a shorter Bondi phase, but their disk also forms at a higher mass and delays accretion by less. For all seeds light enough to form a disk, $m_0\lesssim10^{24}\text{ g}$ (see Sec.~\ref{sec:AM_acc_and_disk_moving_case}), the added time is much shorter than the initial Bondi time. For moving BHs in a Sun-like star, the Bondi time of Eq.~\eqref{eq:tau_acc_Bondi} is therefore always a good estimate of the total accretion time.

It is important to note that these estimates are based on a simple geometrical model in which accretion from the torus and exchanges between the torus and funnel components are neglected. The full problem was investigated through simulations, e.g. in Ref.~\cite{Proga_2003}, which found similar behavior across multiple regimes. However, these simulations focus on the fluid close to and inside the Bondi radius, whereas we consider fluid elements that may originate much farther out. Further work is required to quantitatively describe systems extending well beyond the Bondi radius.

These uncertainties matter most for a static BH in a rapidly rotating star. The delay caused by the disk is proportional to $\Omega_\ast$, and may reach $\sim10^9\text{ yr}$ for a star rotating $\sim100$ times faster than the Sun. If the effects neglected in our model suppressed accretion by a further order of magnitude, such a star could survive for a time comparable to the age of the Universe. In contrast, for a moving BH with initial mass in the asteroid-mass range, the delay is at most $\sim10^4\text{ yr}$, even at 100 times the solar rotation rate. For the star to survive in this case, our estimate would have to be wrong by about six orders of magnitude, so its destruction by a moving BH is a robust conclusion.

\section{Conclusion}
\label{sec:conclusion}

Our main conclusions are as follows. For a static black hole accreting in the core of a rotating Sun-like star, with angular momentum transported only by microscopic viscosity, a disk forms once the BH reaches a mass $m\sim10^{22}\text{ g}$ and persists up to $m\sim10^{29}\text{ g}$, in agreement with Ref.~\cite{Markovic_rotation}. Using simple geometric arguments, we find that the disk drastically slows down accretion compared to the Bondi rate, postponing the destruction of the star by up to $\sim10^7\text{ yr}$. This delay exceeds the Bondi time for asteroid-mass seeds with $m_0\gtrsim4\times10^{19}\text{ g}$. Additional angular momentum transport mechanisms may alter this result, but their effect deep in the stellar core is unknown.

However, if the black hole is moving inside the star -- as is the case for a dynamically captured PBH -- it sweeps up surrounding matter with low angular momentum relative to itself, rather than accreting matter from distant layers. Consequently, disk formation requires a higher mass: for a BH seed of $m_0=10^{17}\text{ g}$ in a rotating Sun-like star, it only happens at $m\sim10^{26}\text{ g}$, once the black hole settles at the center and accretion reverts to the static regime. The disk then persists for $\sim3$ orders of magnitude in mass, but it delays the destruction of the star by only $\sim90\text{ yr}$. This is negligible compared with the initial Bondi time for a seed in the asteroid-mass range. A disk may not form at all if the seed is more massive than $\sim10^{24}\text{ g}$, or if the star rotates slowly enough ($\sim10$ times more slowly than the Sun for $m_0=10^{17}\text{ g}$).

Combining this work, which addresses the impact of stellar rotation on Bondi accretion, with recent simulations of radiative feedback on black holes accreting from within stars \cite{Cantiello_2026,Gottlieb_2026}, we conclude that the Bondi solution provides a viable description of accretion onto PBHs captured by stars for BH masses below $\sim 10^{26}$~g. Above this mass, stellar rotation may lead to the formation of an accretion disk around the BH. However, for captured PBHs with initial masses in the asteroid-mass range, this disk phase is negligibly short compared with the preceding Bondi phase, so that the Bondi timescale in Eq.~\eqref{eq:tau_acc_Bondi} remains a good estimate of the time needed to destroy the star. Stars that have captured PBHs therefore have short lifetimes, which supports constraints on asteroid-mass PBHs from stellar destruction \cite{Esser_2022,Esser_2023,Esser_2025}.

Eventually, when the black hole mass reaches a sizable fraction of the stellar mass, the effects of the stellar structure, such as the density and temperature profiles and convective zones, become important. In these final stages of BH growth, our analysis does not apply. Although the destruction of the star can no longer be prevented, several scenarios are possible depending on the star's total angular momentum.

If the total angular momentum of the star exceeds the critical value in Eq.~(\ref{eq:Jmax}), an $O(1)$ fraction of the stellar mass must be ejected during the last stages of accretion to carry away the excess angular momentum. The total energy of this event, powered by the gravitational collapse of the remaining mass, may be comparable to that of a supernova. Depending on the specific mechanism, it may be followed by a long stage of disk accretion at the Eddington limit. Alternatively, if the star's angular momentum is below the critical value, the star may either be accreted (almost) quietly or pass through another, brief stage of disk accretion, as described in Refs.~\cite{Cantiello_2026,Gottlieb_2026}. A better understanding of these final stages may reveal observable signatures that could serve as a smoking gun for the destruction of stars by primordial black holes.

\acknowledgements{Artificial intelligence tools were used solely to improve the language and structure of the manuscript. We thank Earl Bellinger and Ore Gottlieb for stimulating discussions. NE is supported by a FRIA grant of the Fonds de la Recherche Scientifique-FNRS. PT is supported in part by the Institut Interuniversitaire des Sciences Nucl\'eaires (IISN) Grant No. 4.4503.15. Preprint: ULB-TH/26-26.}

\bibliographystyle{apsrev4-2} 
\bibliography{bibli}
\end{document}